\documentclass[11pt]{article}
\usepackage[margin=1in]{geometry}
\usepackage{mathtools,amssymb,amsthm}
\usepackage{tikz}
\usetikzlibrary{arrows.meta}
\usepackage{caption}
\usepackage{float}
\usepackage{enumitem}
\usepackage{natbib}
\usepackage{microtype}
\usepackage[hidelinks,hypertexnames=false]{hyperref}
\allowdisplaybreaks
\floatstyle{ruled}
\newfloat{algorithm}{htbp}{loa}
\floatname{algorithm}{Algorithm}
\newlist{steps}{enumerate}{1}
\setlist[steps]{label=\arabic*.,leftmargin=1.85em,labelsep=.55em,itemsep=2.5pt,topsep=3pt,parsep=0pt}
\definecolor{ink}{HTML}{263445}
\definecolor{bccTeal}{HTML}{087E75}
\definecolor{accent}{HTML}{285FC6}

\newtheorem{theorem}{Theorem}
\newtheorem{lemma}{Lemma}
\newtheorem{corollary}{Corollary}
\theoremstyle{remark}
\newtheorem{remark}{Remark}

\newcommand{\size}[1]{|#1|}
\newcommand{\ceil}[1]{\lceil#1\rceil}
\newcommand{\floor}[1]{\lfloor#1\rfloor}
\def\F{\mathcal{F}}
\def\M{\mathcal{M}}
\def\poly{\text{poly}}
\newcommand{\enc}{\mathcal{L}}
\newcommand{\wh}{\mathsf{W[1]}}
\newcommand{\dist}{\operatorname{dist}}
\newcommand{\ind}[1]{\mathbf{1}[#1]}
\newcommand{\subhead}[1]{\smallskip\noindent\textbf{#1.}\enspace}

\title{Exact Algorithms for Capacitated $(p,q)$-Flexible $s$--$t$ Connectivity with Nonlinear Costs and Multiple Budgets}
\author{Jingyang Zhao\thanks{Kyung Hee University. Email: \texttt{jingyangzhao1020@gmail.com}.}
\and
Binglin Tao\thanks{Chengdu Technological University. Email: \texttt{bltao@foxmail.com}.}
\and
Mingyu Xiao\thanks{University of Electronic Science and Technology of China. Email: \texttt{myxiao@uestc.edu.cn}.}}
\date{}

\begin{document}
\maketitle

\begin{abstract}
We introduce the budgeted capacitated $(p,q)$-flexible $s$--$t$ connectivity problem with nonlinear costs: given a network with vulnerable arcs, we minimize the cost of installing integer capacities on arcs and internal vertices subject to $d$ resource budgets, where costs and resource use are nondecreasing functions of capacity, so that $p$ units of $s$--$t$ flow can be routed after any set of at most $q$ vulnerable arcs fails. This model covers several well-known problems, including flexible $s$--$t$ connectivity, fault-tolerant paths and flows, fixed-charge flows, and restricted shortest paths. For fixed $d$ and polynomially bounded budgets, we obtain a slice-wise polynomial algorithm parameterized by $p+q$. 
For fixed $p,q,d$, we also obtain a fully polynomial-time approximation scheme that respects all budgets whenever all but at most one budget are polynomially bounded.
\end{abstract}

\section{Introduction}\label{sec:introduction}
Let $G=(V,E)$ be a directed graph with $n$ vertices, $m$ arcs, and distinct terminals $s,t\in V$. Let $Z=E\cup(V\setminus\{s,t\})$ be the set of arcs and internal vertices, and let $E_U\subseteq E$ be the set of \emph{vulnerable} arcs; all remaining arcs in $E\setminus E_U$ are \emph{safe}. To guard against arc failures, we wish to install integer capacities on the elements of $Z$ so that, given $p\in\mathbb{Z}_{\ge1}$ and $q\in\mathbb{Z}_{\ge0}$, at least $p$ units of $s$--$t$ flow can still be routed after any set of at most $q$ vulnerable arcs fails.
Installing capacity is subject to both costs and resource limits. Specifically, we are given $d\in\mathbb{Z}_{\ge0}$ resource budgets $B_1,\ldots,B_d\in\mathbb{Z}_{\ge0}$, where $[k]=\{1,\ldots,k\}$ for $k\in\mathbb{Z}_{\ge0}$ (with $[0]=\varnothing$). For each $z\in Z$, we are given a capacity bound $u_z\in\mathbb{Z}_{\ge0}$ and may purchase a capacity $x_z\in\{0,\ldots,u_z\}$, incurring a cost of $f_z(x_z)$ and consuming $g_{j,z}(x_z)$ units of resource $j$ for each $j\in[d]$. Here $f_z:\{0,\ldots,u_z\}\to\mathbb{Q}_{\ge0}$ and $g_{j,z}:\{0,\ldots,u_z\}\to\mathbb{Z}_{\ge0}$ are nondecreasing functions given as tables with $f_z(0)=0$ and $g_{j,z}(0)=0$.

Consider any purchase $x=(x_z)_{z\in Z}$ and any failure set $D\subseteq E_U$. Let $G-D=(V,E\setminus D)$, and let $\lambda_Z(x,D)$ be the maximum $s$--$t$ flow value in $G-D$ when each surviving arc $e\in E\setminus D$ has capacity $x_e$ and each internal vertex $v\in V\setminus\{s,t\}$ has capacity $x_v$ on its total inflow. The budgeted capacitated $(p,q)$-flexible $s$--$t$ connectivity problem with nonlinear costs (BC-$(p,q)$-FstCP) asks for a minimum-cost purchase satisfying all resource and flow requirements:
\begin{equation}\label{eq:mixed}
\begin{aligned}
\min\quad &F(x)=\sum_{z\in Z}f_z(x_z)\\
\text{subject to}\quad
 &G_j(x)=\sum_{z\in Z}g_{j,z}(x_z)\le B_j &&(j\in[d]),\\
 &\lambda_Z(x,D)\ge p &&(D\subseteq E_U,\ \size{D}\le q),\\
 &x_z\in\{0,\ldots,u_z\} &&(z\in Z).
\end{aligned}
\end{equation}

\subsection{Related Work}\label{sec:related}
\subhead{Flexible connectivity}
When $u_e=1$, $f_e(1)=c_e\in\mathbb{Q}_{\ge0}$, $d=0$, and internal vertices are free and uncapacitated in \eqref{eq:mixed}, the BC-$(p,q)$-FstCP becomes the $(p,q)$-FstCP \citep{conference:adjiashvili:SWAT:22}. 
(Free and uncapacitated internal vertices can be modeled by setting $u_v=p$ and their cost and resource functions to zero.) 
A purchase is an arc set $H$, and each arc in $H$ has unit capacity. By integrality, it seeks a minimum-cost $H$ containing $p$ arc-disjoint $s$--$t$ paths after any allowed failure.

\subhead{Fault-tolerant paths}
When $p=1$, the $(p,q)$-FstCP becomes the $q$-fault-tolerant path problem (FTPP), which requires one surviving path after at most $q$ vulnerable arcs fail. Equivalently, every $s$--$t$ cut in $H$ must contain either a safe arc or at least $q+1$ arcs. 
\citet{conference:adjiashvili:SWAT:22} obtained a polynomial-time algorithm for $q=1$, an $n^{O(q)}$-time algorithm on directed acyclic graphs (DAGs), and a $q$-approximation for $q\ge1$ on general directed graphs. \citet{journal:bentert:TCS:26} proved $\wh$-hardness with respect to $q$. They asked whether the problem is in XP for this parameter and, in particular, whether $q=2$ admits a polynomial-time algorithm.

\subhead{Fault-tolerant flows}
When $q=1$, the $(p,q)$-FstCP becomes the $p$-fault-tolerant flow problem (FTFP), which requires the remaining network to contain $p$ arc-disjoint paths after any single vulnerable arc fails. Equivalently, every $s$--$t$ cut in $H$ must contain at least $p$ arcs, and any cut of size $p$ must consist entirely of safe arcs. 
\citet{conference:adjiashvili:SWAT:22} obtained a $(p+1)$-approximation for variable $p$ and a 2-approximation for fixed $p$. They asked whether one can solve the problem exactly in polynomial time for $p=2$.

\subhead{Integer flows without failures}
When $p=k$ and $q=0$ in \eqref{eq:mixed}, the BC-$(p,q)$-FstCP becomes \emph{nonlinear integer $k$-flow}. Equivalently, one seeks $k$ simple $s$--$t$ paths (repeated paths allowed) minimizing total cost subject to the $d$ budgets, where for each $z\in Z$ the usage $y_z\in\{0,\ldots,u_z\}$ is the number of these paths passing through $z$ and incurs cost $f_z(y_z)$ and resource use $g_{j,z}(y_z)$. Indeed, any feasible purchase $x$ supports an integral $s$--$t$ flow of value $k$, which decomposes (after removing cycles) into $k$ simple paths with usages $y_z\le x_z$; monotonicity gives $F(y)\le F(x)$ and $G_j(y)\le G_j(x)$ for all $j\in[d]$. Conversely, purchasing $x=y$ is feasible. 

Further setting $d=0$, $f_e(a)=c_e\ind{a>0}$ for all $e\in E$ (paying $c_e$ once for each used arc, where $\ind{\cdot}$ is the indicator function), and leaving internal vertices free and uncapacitated yields the classical $k$-fixed-charge flow problem (FCFP), also called minimum edge-cost flow. 
Whether it admits a polynomial-time algorithm for every fixed $k$ remained open~\citep{conference:assadi:ISAAC:12}.

\subhead{Paths using shared arcs}
The minimum shared edges problem ($k$-MSEP) asks for $k$ (not necessarily arc-disjoint) $s$--$t$ paths that minimize the number of arcs in $E$ used by at least two of the paths. 
\citet{journal:omran:JOCO:13} introduced this problem, and \citet{journal:fluschnik:JCSS:19} obtained a fixed-parameter algorithm in $k$ for the undirected unweighted version. 

More generally, given a threshold $r\in[k]$, a capacity bound $u_e\le k$, and a weight $w_e\in\mathbb{Q}_{\ge0}$ for each arc $e\in E$, the minimum shared edges problem with threshold $r$ ($k$-MSEP-$r$) asks for $k$ $s$--$t$ paths such that each arc $e$ is used by $x_e\le u_e$ paths, minimizing the total weight $\sum_{e\in E} w_e\ind{x_e\ge r}$ of arcs used by at least $r$ paths. Thus $r=2$, $w_e=1$, and $u_e=k$ recover the $k$-MSEP, while $r=1$ recovers the $k$-FCFP. 
\citet{journal:assadi:ALG:14} studied this problem under the name minimum vulnerability problem and obtained an $m^{O(k)}$-time algorithm for any fixed threshold $r\ge2$. 

The $k$-MSEP-$r$ can be modeled as a special case of nonlinear integer $k$-flow by setting $d=0$, keeping the capacity bounds $u_e\le k$ and costs $f_e(x_e)=w_e\ind{x_e\ge r}$ for all $e\in E$, and leaving all internal vertices $v\in V\setminus\{s,t\}$ free and uncapacitated.

\subhead{Paths using shared vertices}
Given $\delta\in\mathbb{Z}_{\ge0}$ and $c_e\in\mathbb{Q}_{\ge0}$, the $(k,\delta)$-link-disjoint paths problem (LDP) asks for $k$ arc-disjoint $s$--$t$ paths of minimum total cost such that at most $\delta$ internal vertices in $V\setminus\{s,t\}$ belong to at least two of the paths. For $k=2$, the problem admits polynomial-time algorithms \citep{conference:guo:IJCAI:18,journal:yallouz:TON:18}. 
\citet{conference:tao:AAAI:20} studied the problem for general $k$ and proved that even checking feasibility (i.e., when $c_e=0$) is NP-hard for variable $k$.

More generally, given a threshold $r\in\{2,\ldots,k\}$, the $(k,\delta,r)$-LDP asks for $k$ arc-disjoint $s$--$t$ paths of minimum total cost such that at most $\delta$ internal vertices in $V\setminus\{s,t\}$ belong to at least $r$ of the paths. Thus $r=2$ recovers the $(k,\delta)$-LDP, and \citet{journal:tao:TNSM:23} obtained a polynomial-time algorithm for $r=k$.
Whether the $(k,\delta,r)$-LDP and $(k,\delta)$-LDP admit a polynomial-time algorithm for every fixed $k\ge3$ remained open.

The $(k,\delta,r)$-LDP can be modeled as a special case of nonlinear integer $k$-flow by setting $u_e=1$ and $f_e(x_e)=c_ex_e$ for all $e\in E$, setting $u_v=k$ and $f_v=0$ for all $v\in V\setminus\{s,t\}$, and imposing a single budget ($d=1$) with $B_1=\delta$, $g_{1,e}=0$ for all $e\in E$, and $g_{1,v}(x_v)=\ind{x_v\ge r}$ for all $v\in V\setminus\{s,t\}$.

\subhead{Restricted shortest paths}
Given a cost $c_e\in\mathbb{Q}_{\ge0}$ and a delay $d_e\in\mathbb{Q}_{\ge0}$ for each arc $e\in E$, together with a delay bound $D\in\mathbb{Q}_{\ge0}$, the $k$ arc-disjoint restricted shortest paths problem ($k$-RSPP) asks for $k$ arc-disjoint $s$--$t$ paths of minimum total cost whose total delay is at most $D$. 
When $k=1$, the problem admits a pseudopolynomial-time algorithm for integral delays and a fully polynomial-time approximation scheme (FPTAS) \citep{journal:hassin:MOR:92,journal:lorenz:ORL:01}. 
For variable $k$, \citet{conference:guo:SPAA:15} studied bicriteria approximations, and \citet{journal:sun:JCSS:26} obtained an algorithm that finds at least $k-1$ arc-disjoint paths of total delay at most $D$ and total cost at most the optimum for $k$ paths.
Whether the $k$-RSPP admits an FPTAS for every fixed $k\ge2$ remained open.

After scaling all delays $d_e$ and $D$ to nonnegative integers by a common denominator, the $k$-RSPP can be modeled as a special case of nonlinear integer $k$-flow by setting $u_e=1$ and $f_e(x_e)=c_ex_e$ for all $e\in E$, imposing a single budget ($d=1$) with $B_1=D$ and $g_{1,e}(x_e)=d_ex_e$ for all $e\in E$, and leaving all internal vertices $v\in V\setminus\{s,t\}$ free and uncapacitated.

\begin{figure}[!t]
\centering
\begin{tikzpicture}[
 x=1cm,y=1cm,
 every node/.style={font=\small,align=center,text=ink},
 box/.style={draw=ink!65,fill=white,rounded corners=1.6pt,inner xsep=4pt,inner ysep=4pt,minimum height=9.5mm},
 topbox/.style={box,draw=accent,fill=accent!5,minimum height=8mm},
 subbox/.style={box,draw=ink!70,fill=ink!4,minimum height=9.5mm},
 link/.style={draw=ink!85,line width=.6pt,-{Stealth[length=4.5pt,width=4pt]}},
 redn/.style={link,draw=bccTeal,dash pattern=on 3.2pt off 1.6pt,line width=.85pt},
 smalltext/.style={font=\footnotesize,fill=white,inner sep=1.5pt}]
\node[topbox] (main) at (7.87,0) {\textbf{BC-$(p,q)$-FstCP}};
\node[subbox,minimum width=5.6cm] (class) at (3.05,-1.45) {\textbf{$(p,q)$-FstCP}\\$u_e=1,\ d=0$};
\node[subbox,minimum width=7.6cm] (flow) at (11.06,-1.45) {\textbf{Nonlinear integer $k$-flow}\\$p=k,\ q=0$};
\draw[link] (main.south) -- ++(0,-.28) -| (class.north);
\draw[link] (main.south) -- ++(0,-.28) -| (flow.north);
\node[box,minimum width=2.65cm] (ftf) at (1.53,-3.19) {\textbf{$p$-FTFP}\\$q=1$};
\node[box,minimum width=2.65cm] (ftp) at (4.62,-3.19) {\textbf{$q$-FTPP}\\$p=1$};
\node[box,minimum width=2.92cm] (msepr) at (7.78,-3.19) {\textbf{$k$-MSEP-$r$}\\$w_e\ind{x_e\ge r}$};
\node[box,minimum width=2.98cm] (ldpr) at (11.06,-3.19) {\textbf{$(k,\delta,r)$-LDP}\\Count $x_v\ge r$};
\node[box,minimum width=2.95cm] (krsp) at (14.32,-3.19) {\textbf{$k$-RSPP}\\Total delay};
\foreach \v in {ftf,ftp} \draw[link] (class.south) -- ++(0,-.32) -| (\v.north);
\foreach \v in {msepr,ldpr,krsp} \draw[link] (flow.south) -- ++(0,-.32) -| (\v.north);
\node[box,minimum width=3.28cm] (fix) at (3.05,-5.21) {\textbf{$k$-FCFP}\\$r=1$};
\node[box,minimum width=2.92cm] (mse) at (7.78,-5.21) {\textbf{$k$-MSEP}\\$r=2,\ w_e=1$};
\node[box,minimum width=2.54cm] (ldp) at (11.06,-5.21) {\textbf{$(k,\delta)$-LDP}\\$r=2$};
\node[box,minimum width=2.4cm] (rsp) at (14.32,-5.21) {\textbf{RSPP}\\$k=1$};
\draw[redn] (ftf.south) -- ([xshift=-.87cm]fix.north);
\draw[redn] (ftp.south) -- ([xshift=.87cm]fix.north);
\draw[link] (msepr.south) -- ++(0,-.44) -| ([xshift=1.4cm]fix.north);
\draw[link] (msepr.south) -- (mse.north);
\draw[link] (ldpr.south) -- (ldp.north);
\draw[link] (krsp.south) -- (rsp.north);
\end{tikzpicture}
\caption{Solid arrows lead to special cases. Dashed arrows indicate the reductions in Section~\ref{sec:fault} from the $p$-FTFP and the $q$-FTPP to the $k$-FCFP with $k=p(p+1)$ and $k=q+1$, respectively.}
\label{fig:relations}
\end{figure}
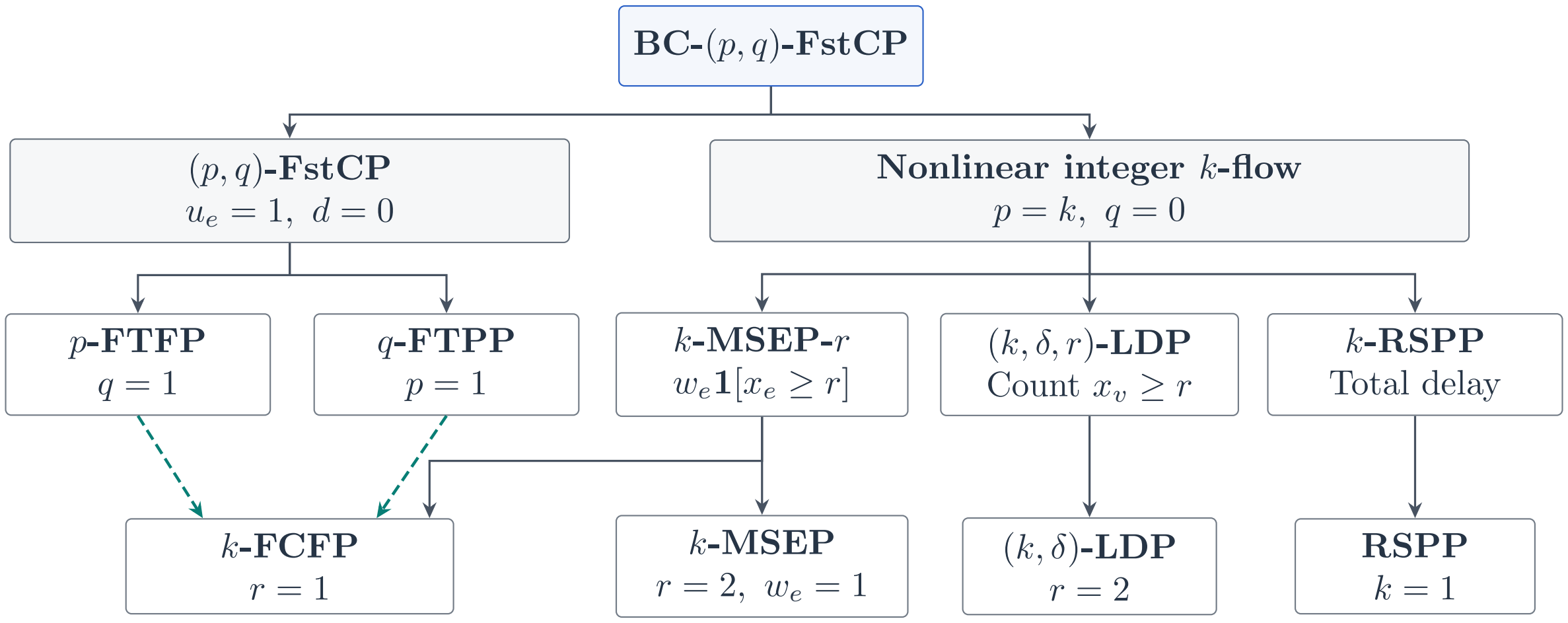

Figure~\ref{fig:relations} summarizes how these problems relate to the BC-$(p,q)$-FstCP as special cases.

\subsection{Our Results}\label{sec:results}
Let $N=n+m$, $K=p+q$ and $\enc$ be the input length. For $K\ge2$, our algorithm finds an optimal purchase for \eqref{eq:mixed} or reports infeasibility in time
\begin{equation}\label{eq:time}
 N^{K^{O(\min\{p,q+1\})}(d+1)^2}\poly(\enc)\prod_{j=1}^d(B_j+1)^2 .
\end{equation}
When $q=0$, we obtain an improved running-time bound (see Theorem~\ref{thm:main}).
Consequently, for fixed $p,q,d$, the algorithm is polynomial when all budgets are polynomially bounded, and without budgets, the problem belongs to XP parameterized by $p+q$. 
Note that it is unlikely to be fixed-parameter tractable (FPT) unless $\mathrm{FPT}=\mathrm{W}[1]$, since even the $q$-FTPP is already $\wh$-hard in $q$~\citep{journal:bentert:TCS:26}. 
Moreover, for every fixed $q\ge1$, we prove that the $(p,q)$-FstCP is $\wh$-hard in $p$ even on simple layered DAGs with unit costs and capacities. This includes the $p$-FTFP at $q=1$.

\paragraph{FPTASes.}
Call a budget \emph{unrestricted} if it is encoded in binary and need not be polynomially bounded. For fixed $p,q,d$, one unrestricted budget already makes exact optimization NP-hard (even for $p=1$ and $q=0$), yet we obtain an FPTAS that respects all budgets whenever at most one is unrestricted and the rest are polynomially bounded.
We also show that with two unrestricted budgets, no polynomial-time constant-factor approximation can respect all budgets unless $\mathrm{P}=\mathrm{NP}$, even on feasible instances in simple DAGs.

\begin{table}[!t]
\centering
\small
\setlength{\tabcolsep}{6.0pt}
\begin{tabular}{@{}llllc@{}}
\hline
Problem & Upper bounds & Arc cost & Budget & $\alpha$\\
\hline
$q$-FTPP & $u_e\in\{1,q+1\}$ & $c_e\ind{x_e\ge1}$ & None & $(q+1)^6$\\
$p$-FTFP & $u_e\in\{p,p+1\}$ & $c_e\ind{x_e\ge1}$ & None & $p^{10}$\\
\hline
$k$-FCFP & $u_e\le k$ & $c_e\ind{x_e\ge1}$ & None & $k^6$\\
$k$-MSEP & $u_e=k$ & $\ind{x_e\ge2}$ & None & $k^6$\\
$k$-MSEP-$r$ & $u_e\le k$ & $w_e\ind{x_e\ge r}$ & None & $k^6$\\
$(k,\delta)$-LDP & $u_e=1,\ u_v=k$ & $c_ex_e$ & $\sum_v\ind{x_v\ge2}\le\delta$ & $k^6$\\
$(k,\delta,r)$-LDP & $u_e=1,\ u_v=k$ & $c_ex_e$ & $\sum_v\ind{x_v\ge r}\le\delta$ & $k^4(k-r+1)^2$\\
$k$-RSPP & $u_e=1$ & $c_ex_e$ & $\sum_e d_ex_e\le D$ & $k^4$\\
\hline
\end{tabular}
\caption{Summary of application bounds. The first two rows use the reductions (in Section~\ref{sec:fault}) to the $k$-FCFP. The last six rows are special cases of nonlinear integer $k$-flow (Section~\ref{sec:nonlinear}).}
\label{tab:paths}
\end{table}

\paragraph{Applications.}
We obtain the first polynomial-time exact algorithms  on general directed graphs for the $q$-FTPP for every fixed $q\ge2$, for the $p$-FTFP for every fixed $p\ge2$, and for the $k$-FCFP, $(k,\delta)$-LDP, and $(k,\delta,r)$-LDP for every fixed $k\ge3$. Moreover, we obtain the first pseudopolynomial-time exact algorithm for the $k$-RSPP with integral delays and the first FPTAS for the $k$-RSPP, both for every fixed $k\ge2$. 
Note that for $k$-MSEP-$r$ with a fixed threshold $r\ge2$, \citet{journal:assadi:ALG:14} achieves a better running-time bound of $m^{O(k)}$, while our result also handles $r=1$, distinct thresholds across arcs, and independent resource budgets.

Table~\ref{tab:paths} summarizes the resulting bounds for the $q$-FTPP and $p$-FTFP as well as for special cases of nonlinear integer $k$-flow. For fixed $d$, the running time in each row is $N^{O(\alpha)}\poly(\enc)$, with the additional factor $(D+1)^2$ for integral delays in the $k$-RSPP.

\section{Preliminaries}\label{sec:preliminaries}
We first simplify \eqref{eq:mixed} in three steps: we move all capacities and charges onto arcs, replace the failure scenarios by a collection of ordinary (failure-free) flows linked by capacity vectors, and decompose an optimal solution into a bounded number of simple paths. Throughout, we use standard results on integral flows, minimum-cost flows, and cuts \citep{book:schrijver:SPRINGER:03}.

\subhead{Reduction to arc-only form}
We first eliminate all vertex capacities and charges. Split each internal vertex $v\in V\setminus\{s,t\}$ subject to charges or capacity restrictions into $v^-$ and $v^+$, redirect incoming arcs to $v^-$ and outgoing arcs from $v^+$, and let the new safe arc $e_v=v^-v^+$ inherit $u_v$, $f_v$, and $g_{j,v}$ ($j\in[d]$). Every unit of flow through $v$ must traverse $e_v$, so this preserves every failure scenario $D\subseteq E_U$, all charges, and the optimum while increasing the graph size by at most a constant factor.

Denoting the resulting graph again by $G=(V,E)$, its vulnerable arcs by $E_U$, and the maximum $s$--$t$ flow value in $G-D=(V,E\setminus D)$ under arc capacities $x_e$ by $\lambda(x,D)$, the problem takes the arc-only form
\begin{equation}\label{eq:model}
\begin{aligned}
\min\quad &F(x)=\sum_{e\in E}f_e(x_e)\\
\text{subject to}\quad
 &G_j(x)=\sum_{e\in E}g_{j,e}(x_e)\le B_j &&(j\in[d]),\\
 &\lambda(x,D)\ge p &&(D\subseteq E_U,\ \size{D}\le q),\\
 &x_e\in\{0,\ldots,u_e\} &&(e\in E).
\end{aligned}
\end{equation}
We allow parallel arcs. As preprocessing, we delete loops, arcs entering $s$ or leaving $t$, and arcs with $u_e=0$ (reporting infeasibility if no arcs remain), and we truncate every remaining capacity bound $u_e$  at $p$, since whenever a flow of value at least $p$ exists, there also exists an integral flow of value $p$ consisting of $p$ simple $s$--$t$ paths.

\subsection{Capacity vectors}\label{sec:vectors}
To eliminate the exponentially many failure scenarios in \eqref{eq:model}, we reformulate the fault-tolerant requirement as $g\in\mathbb{Z}_{\ge1}$ coupled ordinary $s$--$t$ flows of value $J\in\mathbb{Z}_{\ge1}$ each. Specifically, for every arc $e\in E$ and every purchase $x_e>0$, we construct a nonempty list of capacity vectors in $[J]^g$ (for $x_e=0$, only the all-zero vector is allowed). A feasible solution picks one vector $(c_{1,e},\ldots,c_{g,e})$ from the list of $x_e$ for each $e\in E$ and satisfies
\begin{equation}\label{eq:flows}
 \text{for each }i\in[g],\quad
 \text{there is an integral $s$--$t$ flow of value }J\text{ with capacities }c_{i,e}.
\end{equation}
Intuitively, all $g$ flows share the same purchase $x_e$ (we incur the cost $f_e(x_e)$ and resource use $g_{j,e}(x_e)$ only once) and the same chosen vector, with no coupling beyond the individual coordinates $c_{i,e}$ (for instance, $(2,1)$ allows two units in the first flow and one in the second). The objective, budgets, and purchase bounds remain those of \eqref{eq:model}. When there are no failures ($q=0$), we simply take $g=1$, $J=p$, and the singleton list $\{(x_e)\}$ for each $x_e$. Note that when $q\ge1$, every coordinate of every vector for $x_e>0$ is at least $1$, so purchasing even one unit on an arc provides at least one unit of capacity in every flow.

\subhead{Representing failures}
Assume now that $q\ge1$, and fix a purchase $x$ with support $H=\{e\in E:x_e>0\}$. Failures outside $H$ have no effect. By the max-flow min-cut theorem, $x$ violates the flow requirements in \eqref{eq:model} if and only if we can disconnect $s$ from $t$ in $H$ by first deleting a failure set $D\subseteq E_U\cap H$ of size at most $q$, and then deleting a set $C\subseteq H\setminus D$ of surviving arcs of total capacity less than $p$.
To treat the two deletions symmetrically, define
\[
 A=p,\quad a_e=x_e,\qquad B=q+1,\quad
 b_e=\begin{cases}1& e\in E_U,\\B& e\notin E_U.\end{cases}
\]
Writing $a(C)=\sum_{e\in C}a_e$ and $b(D)=\sum_{e\in D}b_e$, the condition $b(D)<B$ holds exactly when $D$ contains at most $q$ vulnerable arcs and no safe arc. Thus,
\begin{equation}\label{eq:delete}
 \min_{\substack{D\subseteq E_U\\ \size D\le q}}\lambda(x,D)\ge p
 \quad\Longleftrightarrow\quad
 \begin{gathered}
 s\leadsto t\text{ in }H\setminus(C\cup D)\text{ whenever}\\
 C,D\subseteq H,\quad C\cap D=\varnothing,\quad a(C)<A,\quad b(D)<B .
 \end{gathered}
\end{equation}
Notice that the right-hand side of \eqref{eq:delete} is completely symmetric in $(A,a,C)$ and $(B,b,D)$, so we may swap their roles whenever doing so yields fewer coordinates.

To encode \eqref{eq:delete} using \eqref{eq:flows}, we want every pair $(C,D)$ satisfying the deletion bounds in \eqref{eq:delete} to have some coordinate $i\in[g]$ that assigns capacity $a_e$ to every arc $e\in C$ and capacity at most $Ab_e$ to every arc $e\in D$. We construct these coordinates recursively using a rooted tree whose branching rule guarantees that some leaf avoids all arcs in $C$.

\begin{lemma}\label{lem:certificate}
For either ordering of $(A,a)$ and $(B,b)$, there exist lists with $g=A^{B-1}$ and $J=AB$ such that \eqref{eq:flows} is equivalent to \eqref{eq:delete} for every purchase $x$.
\end{lemma}
\begin{proof}
Consider a rooted tree in which every internal node has $A$ children and every leaf lies at depth $B-1$; the leaves index the $g=A^{B-1}$ coordinates. Each node carries a subset $Z\subseteq H$, initialized to $Z=\varnothing$ at the root. Moving from a parent to its children, each child inherits its parent's set, and any arc $e\in H$ not yet in the parent's set may be added to the sets of at most $a_e$ children. At leaf $i$ with set $Z_i$, define the capacity vector by
\begin{equation}\label{eq:tree}
 c_{i,e}=
 \begin{cases}
 Ab_e & e\in Z_i,\\
 a_e  & e\notin Z_i .
 \end{cases}
\end{equation}
Because this branching rule applies independently to each arc $e$, the valid vectors for $x_e$ depend only on $a_e$ and $b_e$ and can be listed separately for each arc.

\subhead{From \eqref{eq:flows} to \eqref{eq:delete}}
Suppose sets $\{Z_i\}_{i\in[g]}$ realize a choice of vectors satisfying \eqref{eq:flows}, and take any $C,D\subseteq H$ as in \eqref{eq:delete}. Walk down from the root while keeping the current set disjoint from $C$: at any internal node, each arc $e\in C$ outside the current set enters at most $a_e$ children, so in total at most $a(C)<A$ children acquire an arc of $C$, leaving at least one child whose set remains disjoint from $C$. Thus we reach a leaf $i$ with $Z_i\cap C=\varnothing$. Since $a_e\le Ab_e$ for every $e\in H$, deleting $C\cup D$ removes at most $a(C)+Ab(D)\le (A-1)+A(B-1)=AB-1$ units of capacity in coordinate $i$. Because \eqref{eq:flows} guarantees flow value $J=AB$ in coordinate $i$, at least one unit of $s$--$t$ flow survives in $H\setminus(C\cup D)$.

\subhead{From \eqref{eq:delete} to \eqref{eq:flows}}
Assume \eqref{eq:delete}. We construct the node sets top-down so that every node at depth $j$ has a set $Z$ supporting an integral $s$--$t$ flow of value $j$ under capacities $b_e$. This holds trivially at the root ($j=0$). Given an internal node at depth $j<B-1$ with set $Z$, fix an integral $s$--$t$ flow $f$ of value $j$ on $Z$ under capacities $b_e$.

Build an auxiliary graph consisting of the residual arcs of $f$ on $Z$ (each given auxiliary capacity $A$) together with all arcs $e\in H\setminus Z$ (each given auxiliary capacity $a_e$). We claim that every $s$--$t$ cut in this auxiliary graph has capacity at least $A$. Otherwise, let $F$ be the set of arcs of $H$ leaving the cut. Since the cut capacity is less than $A$, no residual arc of $f$ on $Z$ leaves the cut; hence $f$ saturates every arc in $F\cap Z$ and sends no flow back into the cut, giving $b(F\cap Z)=j<B$. The remaining arcs satisfy $a(F\setminus Z)<A$. Deleting $(F\setminus Z)\cup(F\cap Z)$ then disconnects $s$ from $t$ in $H$, contradicting \eqref{eq:delete}.

By integrality of flows, the auxiliary graph contains $A$ unit $s$--$t$ paths, which we assign one to each child. For each child, form its set by adding to $Z$ the arcs of $H\setminus Z$ used by its assigned path. Since each $e\in H\setminus Z$ has auxiliary capacity $a_e$, it enters at most $a_e$ children. Moreover, each assigned path has at least one unit of residual capacity along its arcs in $Z$, so it augments $f$ to an integral flow of value $j+1$ under capacities $b_e$ in that child. The augmentations for different children are performed independently from the same parent flow $f$; hence a residual arc may be used by several children even if its residual capacity is only one.

Finally, at any leaf $i$ (depth $B-1$), $Z_i$ supports $B-1$ units of flow under $b_e$, so every $s$--$t$ cut $F\subseteq H$ satisfies $b(F\cap Z_i)\ge B-1$. If $b(F\cap Z_i)=B-1<B$, then \eqref{eq:delete} forces $a(F\setminus Z_i)\ge A$. In either case,
\[
 \sum_{e\in F}c_{i,e}=A b(F\cap Z_i)+a(F\setminus Z_i)\ge AB.
\]
By the max-flow min-cut theorem and integrality, \eqref{eq:flows} holds.
\end{proof}

\paragraph{Example ($p=q=2$).}
For $p=q=2$ with unit capacities, swap the two roles so that $A=q+1=3$ (for failures) and $B=p=2$ (for the surviving flow). The tree has depth $1$ with $g=3$ leaves, and $J=AB=6$. A safe arc has $a_e=3$ and $b_e=1$ and therefore takes $(3,3,3)$, whether or not it enters a leaf. A vulnerable arc has $a_e=1$ and $b_e=1$, so it enters at most one leaf and takes either $(1,1,1)$ or a permutation of $(3,1,1)$. For any two failed vulnerable arcs, at least one leaf contains neither of them and thus assigns both capacity $1$; removing one more arc there costs at most $3$ units, leaving at least $6-2-3=1$ unit of flow.

\subhead{Size of the lists}
Choosing whichever ordering of $(A,a)$ and $(B,b)$ yields fewer coordinates and setting $\kappa=gJ$, we obtain
\begin{equation}\label{eq:units}
 J=p(q+1),\qquad g=\min\{p^q,(q+1)^{p-1}\},\qquad
 \kappa=\min\{(q+1)p^{q+1},p(q+1)^p\}.
\end{equation}
These formulas also hold when $q=0$ ($g=1$, $J=\kappa=p$). The tree has $\sum_{j=0}^{B-1}A^j\le Bg\le\kappa$ nodes, so enumerating the list of valid vectors for each arc and each purchase level takes $2^{O(\kappa)}\poly(\enc)$ time.

\subsection{An optimal purchase and its paths}
Our algorithm will search over a decomposition of the $g$ flows in \eqref{eq:flows} into $\kappa=gJ$ simple $s$--$t$ paths. To make comparisons between purchases clean, we first break ties so that all optimal purchases share the same support. Let $D_f\in\mathbb{Z}_{\ge1}$ be a common denominator for all cost values, number the arcs from $0$ to $m-1$, and replace $f_e(x_e)$ by
\[
 \widehat f_e(x_e)=2^mD_f f_e(x_e)+2^{i(e)}\ind{x_e>0},
\]
where $i(e)$ is the index of $e$. Since $\sum_{e\in E}2^{i(e)}<2^m$, the original cost always takes priority, and ties are broken lexicographically by the support indicator in decreasing index order. Every nonzero purchase now has positive integer cost.

For a purchase $x$, let $a_0(x)=\sum_{e\in E}\widehat f_e(x_e)$ be its perturbed cost and $a_j(x)=G_j(x)$ for $j\in[d]$. Denote the charges incurred by the first purchased unit on arc $e$ by $a_{0,e}=\widehat f_e(1)$ and $a_{j,e}=g_{j,e}(1)$ ($j\in[d]$). By monotonicity, removing a purchased arc from $x$ saves at least these charges, while adding an unpurchased arc at capacity $1$ incurs exactly these charges.

Let $\bar u$ be the maximum sum of entries in any listed capacity vector, so $\bar u\le\kappa$; when $q=0$, $\bar u$ is simply the largest remaining capacity bound. Assume \eqref{eq:model} is feasible, let $x^*$ be an optimal purchase under the perturbed costs, and let $H$ be its support. Fix capacity vectors and integral flows witnessing \eqref{eq:flows} for $x^*$ (for convenience in comparisons, set $c_{i,e}=1$ for all $e\notin H$, since buying one unit allows at least this capacity in every coordinate). Removing cycles from each of the $g$ flows on $H$ and decomposing them into unit paths yields $\kappa=gJ$ simple $s$--$t$ paths $P_1,\ldots,P_\kappa$. Their union equals $H$, because dropping any unused arc from $x^*$ would strictly reduce its cost. Moreover, each arc appears on at most $\bar u$ of these paths, though the union of the paths may contain directed cycles when $g>1$.

To solve \eqref{eq:flows}, we construct a family $\F$ of arc sets that separates samples on these paths and use it in a dynamic program. Section~\ref{sec:algorithm} first presents the dynamic program assuming $\F$ is given; Section~\ref{sec:split} then constructs $\F$ by extending path ends and proves that it has the required separators.

\section{A Reduction to Finding Balanced Separators}\label{sec:algorithm}

We seek a family $\F$ of arc sets that split samples on the optimal paths with few crossings. This lets us retain one solution per table entry.

\subsection{Balanced separators}\label{sec:property}

\begin{figure}[!t]
\centering
\begin{tikzpicture}[x=1.25cm,y=1cm,>=Stealth,
v/.style={circle,minimum size=5.2mm,inner sep=0pt,draw=ink!75,fill=white,text=ink,font=\small},
real/.style={->,line width=.75pt,ink},
part/.style={->,line width=1.2pt,bccTeal},
alt/.style={->,line width=1pt,accent,dashed}]
\node[v] (s) at (0,.65) {$s$};
\node[v] (u) at (1.5,1.3) {$u$};
\node[v] (c) at (3.35,1.3) {$c$};
\node[v] (d) at (5.25,1.3) {$d$};
\node[v] (v) at (7.1,1.3) {$v$};
\node[v] (a) at (3.35,0) {$a$};
\node[v] (b) at (5.25,0) {$b$};
\node[v] (t) at (8.6,.65) {$t$};
\draw[real] (s)--(u);
\draw[real] (v)--(t);
\draw[part] (u)--(c);
\draw[part] (c)--node[above,font=\small] {$Y$}(d);
\draw[part] (d)--(v);
\draw[real] (s)--(a);
\draw[real] (a)--node[below,font=\small] {$ab\notin M$}(b);
\draw[real] (b)--(t);
\draw[alt] (u)--(a);
\draw[alt] (b)--(v);
\end{tikzpicture}
\caption{The two solid paths form $H$. All capacities are one. Only $cd$ costs one, and all other arcs are free. The cheaper path $uabv$ has the same size and balances as $Y=\{uc,cd,dv\}$ but uses $ab$ from the second path. An index with $M\cap H=Y$ excludes $ab$.}
\label{fig:index}
\end{figure}
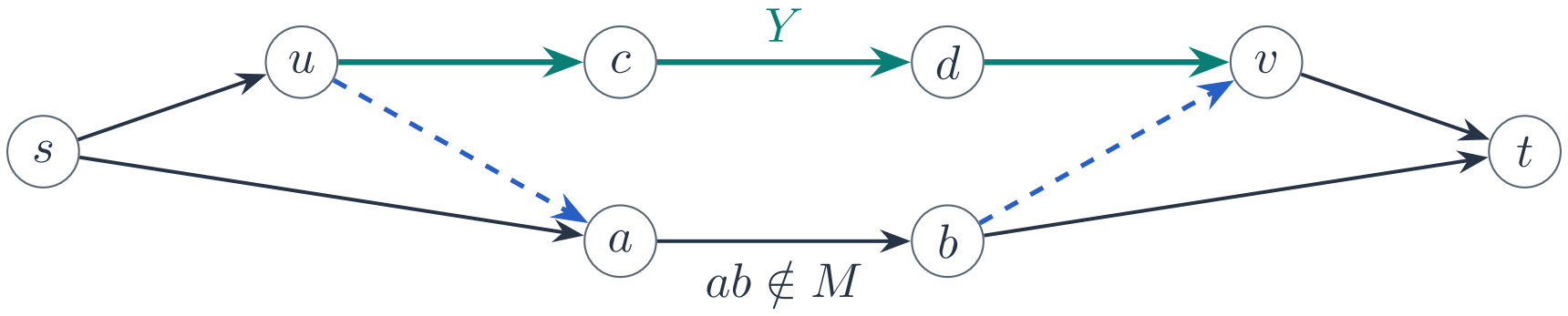

Let $Y$ be a part of the optimal support $H$. A cheaper partial solution on a different arc set may conflict with $H\setminus Y$ even when its flow balances agree with those on $Y$ (Figure~\ref{fig:index}). To avoid such conflicts, restrict the choice of arcs to a set $M$ with $M\cap H=Y$. We call $M$ an \emph{index} for $Y$.

\par
\begin{samepage}
A \emph{position} is one occurrence of an arc on one of the $\kappa$ paths. An arc shared by several paths contributes one position per path. For $S\subseteq E$, let $\partial(S)$ count pairs of consecutive positions on a path with exactly one arc in $S$, summed over all paths. We call each such pair a \emph{crossing}. For a set $T$ of positions let $T(S)$ count its positions with arcs in $S$.\par
\end{samepage}

Fix integers $W\ge 2\kappa$ and $b\ge8W$. An arc set $S$ is a \emph{balanced separator} for a sample $T$ of $b$ distinct positions if
\begin{equation}\label{eq:split}
 \partial(S)\le W,\qquad T(S)\ge4W,\qquad T(E\setminus S)\ge4W .
\end{equation}
The sample size $b$ will bound the number of segments. Each side omits at least $4W$ sampled positions, leaving room for the new segments created by at most $W$ crossings.

We require $\F$ to contain a balanced separator for every such sample on the paths of one optimum. If there are fewer than $b$ positions on these paths, this condition is vacuous. We also include all singleton arc sets and close $\F$ under complements. We seek a family of size $N^{O(W)}$.

\subsection{Combining partial flows}\label{sec:table}
Let $\M$ consist of all intersections of at most $b$ members of $\F$, including $E$ as the empty intersection. These intersections serve as indices. A candidate uses a set $Y$ of arcs. On each $e\in Y$ choose a purchase $x_e>0$ and $g$ nonnegative integral flow amounts, not all zero, bounded by a single vector from the list for $x_e$. Set all other purchases and amounts to zero.

For each flow $i\in[g]$ and vertex $v\in V$, let $\pi_{vi}$ be the outgoing amount minus the incoming amount. Let $\beta_j=G_j(x)$ be the total use of resource $j$. Writing $\pi=(\pi_{vi})_{v\in V,i\in[g]}$ and $\beta=(\beta_j)_{j\in[d]}$, store a cheapest candidate under the perturbed costs found in $\mathsf{DP}[r,M,\pi,\beta]$ for its balances and totals whenever
\[
 |Y|=r,\qquad Y\subseteq M\in\M,\qquad
 |\{(v,i):\pi_{vi}\ne0\}|\le 2b,\qquad \beta_j\le B_j\quad(j\in[d]).
\]
Store its arcs as well, to check disjointness when merging.

\begin{algorithm}[!t]
\caption{Combining partial flows for a family $\F$}\label{alg:exact}
\small
\begin{steps}
\item Form $\M$ and start with an empty table. On each arc try every positive purchase and all allowed flow amounts. Insert each candidate into every eligible entry with $r=1$, retaining a cheapest one.
\item For $r=2,\ldots,m$, try all pairs of stored candidates whose sizes sum to $r$. If their arc sets are disjoint, take their union, add balances, resource totals and costs, and insert as in Step 1.
\item With $M=E$, require balances $J$ at $s$, $-J$ at $t$ and zero elsewhere for each flow. Return a cheapest such candidate over all sizes and resource totals, or report infeasibility if none exists.
\end{steps}
\end{algorithm}

\subsection{Decomposing the optimum}
\subhead{Replacement}
Let $M\cap H=Y$ and restrict the optimum to $Y$. A candidate in the same entry avoids $H\setminus Y$ and preserves all balances and resource totals. If it costs no more than the restriction, replacing the restriction by this candidate yields another optimum. Its support must still be $H$ by the perturbation. Thus the candidate uses exactly $Y$, even if the purchases or flow amounts differ.

\subhead{Segments of the optimal paths}
Call $Y\subseteq H$ \emph{admissible} if we can divide the $\kappa$ paths into at most $b$ segments in total, each a nonempty sequence of consecutive positions on one path. Each segment must either lie entirely in $Y$ or have all its arcs outside some member of $\F$ that contains $Y$. Call these segments \emph{inside} and \emph{outside}, respectively.

Intersecting the sets for the outside segments yields an index $M$ with $M\cap H=Y$. Each inside segment contributes only at its two ends to the balances of its flow. Thus the restriction to $Y$ has at most $2b$ nonzero balances.

\begin{lemma}\label{lem:parts}
If $\F$ contains the required separators, every admissible $Y$ with $|Y|>1$ splits into two nonempty admissible sets.
\end{lemma}
\begin{proof}
If there are fewer than $b$ positions, every subset of $H$ is admissible. Use one segment per position and the complement of the corresponding singleton for each outside segment.

Otherwise sample the first position of each segment and add distinct positions to obtain a sample $T$ of size $b$. Take a balanced separator $S$ for $T$. For $Y\cap S$, keep the old divisions inside $S$ and merge consecutive positions outside $S$ on each path into outside segments with set $S$. The old sets still work for the retained outside pieces.

Each new segment starts at a path beginning, just after a crossing of $S$, or at an old first position in $S$. Thus the number of segments is at most
\[
 \kappa+\partial(S)+T(S)\le\kappa+W+b-4W\le b-2W.
\]
The same argument applies to $Y\setminus S$ using the complement of $S$.

If one part is empty, we now have a division for $Y$ with at most $b-2W$ segments. Isolate each occurrence of any one arc $e\in Y$ as a separate segment. This adds at most two segments per occurrence, hence at most $2\bar u\le W$ in total since $\bar u\le\kappa\le W/2$. The same division works for both children. For $Y\setminus\{e\}$ use $E\setminus\{e\}$ on the isolated positions. For the other child, $\{e\}$ excludes every segment except the isolated positions.
\end{proof}

\begin{theorem}\label{thm:table}
Let $\F$ be a family of $N^{O(W)}$ arc sets containing all singletons and closed under complements. If the instance is feasible, suppose $\F$ contains a balanced separator for every sample of $b$ positions on the paths of some optimum for the perturbed costs. Given $\F$, Algorithm~\ref{alg:exact} solves \eqref{eq:model} exactly in time
\begin{equation}\label{eq:table}
 N^{O(bW)}\poly(\enc)\prod_{j=1}^d(B_j+1)^2 .
\end{equation}
\end{theorem}
\begin{proof}
Assume the instance is feasible. For each nonempty admissible $Y\subseteq H$, the entry with the index above recovers exactly the arc set $Y$ with the cost, balances and resource totals of the optimal restriction. For singletons this follows from Step 1 and replacement. For larger sets apply Lemma~\ref{lem:parts}. By induction on $|Y|$, both children recover their arc sets. They are disjoint, so Step 2 tries their union. Replacement at the parent proves the induction step.

Taking each path as one inside segment makes $H$ admissible with index $E$. Step 3 therefore recovers an optimum. Conversely, every candidate returned by Step 3 meets the budgets and satisfies \eqref{eq:flows} by its balances. In particular the algorithm reports infeasibility if no solution exists.

\subhead{Running time}
There are at most $\size{\F}^{O(b)}=N^{O(bW)}$ indices. The nonzero balances have at most $(ng(2mJ+1))^{O(b)}$ choices. A fixed purchase on one arc allows at most $(J+1)^g$ tuples of flow amounts. Both bounds are $N^{O(bW)}$ since $g,J\le\kappa\le W\le b$. This also covers the lists in Lemma~\ref{lem:certificate}. We try all pairs of entries and all parent indices. A pair determines the parent resource totals, so the budgets contribute only $\prod_j(B_j+1)^2$.
\end{proof}

It remains to construct $\F$ without knowing the optimal paths.

\section{Finding Balanced Separators by Extending Path Ends}\label{sec:split}

Cover a prefix and a suffix of each path by separate arc sets. Require each set to miss at least a quarter of the sample and the union of all $2\kappa$ sets to cover less than an eighth. Choose portions of maximum total length subject also to a bound on crossings. If we can extend one portion by changing only its covering set, maximality forces the new union to cover at least an eighth. It still covers less than $1/8+3/4=7/8$.

A \emph{run} of an arc set is a maximal nonempty sequence of consecutive positions in the set on one path. Each run accounts for at most two crossings. Set
\begin{equation}\label{eq:width}
 U=32\kappa\bar u(d+1),\qquad W=12\kappa U,\qquad b=32W .
\end{equation}
There are $2\kappa$ ends. If we can assign at most $3U$ runs of the union to each end, the number of crossings is at most $2\cdot 2\kappa\cdot 3U=W$. We choose $b=32W$ so that an eighth of the sample is exactly the $4W$ positions required in \eqref{eq:split}.

\subhead{Potentials from minimum-cost flows}
We use minimum-cost flow first to find a path whose ends can grow and then to find a set covering the extension. In both steps we control how much a potential $h:V\to\mathbb{R}$ rises along the paths. For $e=uv$ put $\Delta_e h=h(v)-h(u)$. For lengths $w_e\ge0$ the \emph{total excess} is $F_w(h)=\sum_e[\Delta_e h-w_e]_+$, where $[x]_+=\max\{x,0\}$. On any arc set, the sum of the positive rises is at most its length plus $F_w(h)$.

Let $\phi$ be an integral minimum-cost flow for prescribed balances, with costs $w_e$ and integer capacities $c_e\ge1$. Its residual graph contains $uv$ of length $w_e$ if $\phi_e<c_e$ and $vu$ of length $-w_e$ if $\phi_e>0$. A negative cycle would lower the cost. Thus shortest distances $h$ from a new source joined to all vertices by zero-length arcs are finite and satisfy
\begin{equation}\label{eq:residual}
 \phi_e<c_e\ \Longrightarrow\ \Delta_e h\le w_e,\qquad
 \phi_e>0\ \Longrightarrow\ \Delta_e h\ge w_e .
\end{equation}
Now suppose a potential $y:V\to\mathbb{R}$ satisfies $y(v)-y(u)\le[\rho]_+$ for each residual arc $uv$ of length $\rho$. For example, shifting $h$ and truncating it to an interval preserves this inequality. On unused arcs the forward step implies $\Delta_e y\le w_e$. On used arcs the reverse step implies $\Delta_e y\ge0$. Each used arc carries at least one unit, so
\begin{equation}\label{eq:clip-bound}
 F_w(y)\le\sum_{e:\phi_e>0}\Delta_e y
 \le\sum_e\phi_e\Delta_e y .
\end{equation}
By flow conservation, only the values at vertices with nonzero balance contribute to the last sum.

\subsection{Separating the two ends of a path}\label{sec:gap}

Choose a prefix and a suffix on each path, with no common arc on that path. An empty prefix includes $s$ and an empty suffix includes $t$. Let $A$ be the union of the arcs in these portions. We keep the purchases on $A$ and ask how cheaply we can complete the flows. We normalize each charge by a lower bound on the savings from dropping $H\setminus A$.

For $0\le j\le d$ let $C_j=\sum_{e\in H\setminus A}a_{j,e}$, counting each arc once. Choose $D_j=1$ if $C_j=0$ and $C_j\le D_j<2C_j$ otherwise. For $C_j>0$, we can start with its largest summand and double until we reach $C_j$. Thus the algorithm need only try the scales
\begin{equation}\label{eq:scale}
 D_j\in\{1\}\cup\{2^h a_{j,e}:a_{j,e}>0,\ 0\le h\le\ceil{\log_2 m},\ h\in\mathbb Z\}.
\end{equation}
The algorithm uses lengths $\ell$ determined by these scales. To compare completions we use lengths $w$, setting the cost of each retained arc to zero.
\begin{equation}\label{eq:length}
 \ell_e=20\kappa\sum_{j=0}^d\frac{a_{j,e}}{D_j},\qquad
 w_e=\begin{cases}0&e\in A,\\ \ell_e&e\notin A,\end{cases}
 \qquad \sum_{e\in H}w_e=20\kappa\sum_{j=0}^d C_j/D_j\le20\kappa(d+1).
\end{equation}

\begin{lemma}[A gap between two ends]\label{lem:gap}
If $A\ne H$, some path $P$ among $P_1,\ldots,P_\kappa$ admits $y:V\to[0,10]$ with $y(v)=0$ on its prefix vertices and $y(v)=10$ on its suffix vertices, satisfying
\begin{equation}\label{eq:rise}
 F_w(y)\le10J,\qquad
 \sum_{j=1}^{\kappa}\sum_{e\in P_j}[\Delta_e y]_+\le U .
\end{equation}
\end{lemma}
\begin{proof}
\subhead{The cost of completing the flows}
For each coordinate $i$, minimize $\sum_e w_e\phi_e$ over integral flows of value $J$ with capacities $c_{i,e}$. Recall that $c_{i,e}=1$ off $H$. Suppose all $g$ minima are below $10J$. Each arc in the union $H'$ of the new supports carries at least one unit in some flow. Thus $\sum_{e\in H'\setminus A}\ell_e<10gJ=10\kappa$.

Keep the purchases on $A\cup(H\cap H')$, buy one unit on $H'\setminus H$ and drop the rest. The resulting purchase $x'$ supports the new flows, since each new arc allows one unit per coordinate. For every $j$, including $j=0$,
\[
 a_j(x')-a_j(x^*)\le
 \sum_{e\in H'\setminus H}a_{j,e}-\sum_{e\in H\setminus(A\cup H')}a_{j,e}
 =\sum_{e\in H'\setminus A}a_{j,e}-C_j .
\]
By \eqref{eq:length}, $\sum_{e\in H'\setminus A}a_{j,e}<D_j/2$. This sum is zero by integrality if $C_j=0$, and strictly below $C_j$ otherwise. Since $C_0>0$, we have a cheaper feasible purchase, a contradiction.

\subhead{The gap}
Fix a coordinate with minimum cost $M\ge10J$. Let $\phi$ be its minimizing flow, $c_e$ its capacities and $h$ its residual distances. By \eqref{eq:residual}, $c_e[\Delta_e h-w_e]_+=\phi_e(\Delta_e h-w_e)$, since a positive excess requires saturation and a negative difference requires zero flow. The $J$ original paths $P$ of this coordinate use each arc at most $c_e$ times in total. As $w_e=0$ on $A$,
\[
 \sum_P\sum_{e\in P\cap A}[\Delta_e h]_+
 \le\sum_e c_e[\Delta_e h-w_e]_+
 =J(h(t)-h(s))-M\le J(h(t)-h(s)-10).
\]
Choose a path $P$ whose inner sum is at most $h(t)-h(s)-10$. Let $\alpha$ be the largest $h$ on its prefix and $\gamma$ the smallest $h$ on its suffix. The rise from $s$ to a prefix maximum and the rise from a suffix minimum to $t$ use disjoint arcs in $A$. Hence
\[
 \alpha-h(s)+h(t)-\gamma
 \le\sum_{e\in P\cap A}[\Delta_e h]_+
 \le h(t)-h(s)-10 .
\]
Thus $\gamma-\alpha\ge10$. Set $y(v)=\min\{10,[h(v)-\alpha]_+\}$. It has the required values on both portions. By \eqref{eq:clip-bound}, $F_w(y)\le J(y(t)-y(s))=10J$. Each arc occurs on at most $\bar u$ paths, so \eqref{eq:length} bounds the sum of the positive rises by $\bar u(20\kappa(d+1)+10J)\le U$.
\end{proof}

\subsection{Separating two sets with few starts}\label{sec:searches}
The algorithm can guess $\ell$ without knowing $A$ or $y$. Since $w\le\ell$, we have $F_\ell(y)\le F_w(y)$. We want to separate all vertices with $y<1$ from selected targets with $y\ge3$. The gap of two limits how many starts the algorithm needs to guess.

\subhead{The search}
For disjoint vertex sets $L,R$ with $R\ne\varnothing$, an \emph{$L$--$R$ flow} has nonnegative net outflow on $L$, nonnegative net inflow on $R$, and zero balance elsewhere. Its value is the total net outflow on $L$. With unit arc capacities, find an integral flow minimizing
\begin{equation}\label{eq:profit}
 \ell(f)-\operatorname{val}(f),\qquad \ell(f)=\sum_e\ell_e f_e .
\end{equation}
Join a new source to each start in $L$ and each target in $R$ to a new sink by free arcs. Add a direct arc from the new source to the new sink of cost one per unit. Set all new capacities to $m$ and send $m$ units. Any original flow $f$ extends by sending $m-\operatorname{val}(f)\ge0$ units directly, so the cost is $m$ plus \eqref{eq:profit}.

Discard the added arcs. Let $\dist_f(v,R)$ be the shortest distance from $v$ to $R$ in the residual graph of $f$ on the original arcs, with length $\ell_e$ forward and $-\ell_e$ backward. Return
\begin{equation}\label{eq:distance}
 z(v)=\min\{1,[1-\dist_f(v,R)]_+\},
\end{equation}
with $z(v)=0$ when $R$ is unreachable.

\begin{lemma}[Few starts]\label{lem:starts}
Suppose $y<1$ on $L$, $y\ge3$ on $R$ and $F_\ell(y)\le10J$. Some $L'\subseteq L$ of size at most $10J$ has the following property. Every optimal integral flow for \eqref{eq:profit} from $L'$ to $R$ yields $z=0$ on all of $L$, $z=1$ on $R$ and $F_\ell(z)\le10J$.
\end{lemma}
\begin{proof}
For any optimum $f$ from $L$ to $R$ of value $a$, the zero flow implies $\ell(f)\le a$. By flow conservation and unit capacities,
\[
 2a\le\sum_e f_e\Delta_e y\le\ell(f)+F_\ell(y)\le a+10J .
\]
Thus $a\le10J$. Take $L'$ to be the vertices of positive net outflow in one such optimum. Integrality implies $|L'|\le10J$. This optimum remains feasible for $L'$, and every flow from $L'$ is feasible for $L$. Hence the optimal values agree, and every optimum for $L'$ is optimal for $L$, even if $L'$ is empty.

Let $f$ be any such optimum, and put $a=\operatorname{val}(f)$. No residual cycle has negative length and no simple residual $L$--$R$ path has length below one. Sending a unit around such a cycle or along such a path would decrease \eqref{eq:profit}. Hence \eqref{eq:distance} yields $z=0$ on $L$ and $z=1$ on $R$.

Consider a residual arc $uv$ of length $\rho$. If $v$ can reach $R$, then $\dist_f(u,R)\le\rho+\dist_f(v,R)$. Truncating as in \eqref{eq:distance} yields $z(v)-z(u)\le[\rho]_+$. If $v$ cannot reach $R$, the same bound follows from $z(v)=0$. Hence \eqref{eq:clip-bound} yields $F_\ell(z)\le\sum_e f_e\Delta_e z=a\le10J$.
\end{proof}

\subsection{Constructing the separator family}\label{sec:family}

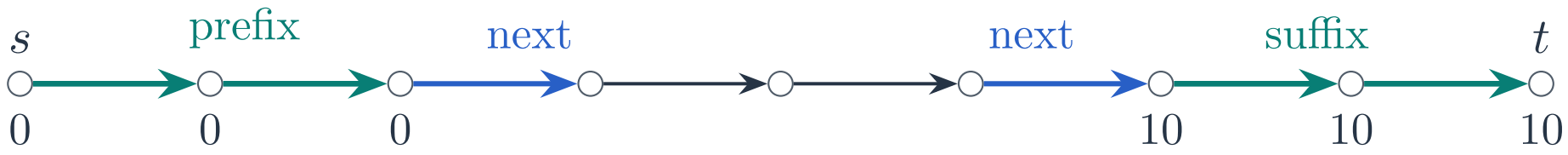
\begin{figure}[!t]
\centering
\begin{tikzpicture}[x=1.48cm,y=1cm,>=Stealth,
 pt/.style={circle,draw=ink!80,fill=white,inner sep=1.9pt},
 line/.style={->,ink,line width=.75pt},
 keep/.style={->,bccTeal,line width=1.25pt},
 add/.style={->,accent,line width=1.15pt}]
\foreach \i in {0,...,8}{\node[pt] (v\i) at (\i,0) {};}
\foreach \i/\j in {0/1,1/2,6/7,7/8}\draw[keep] (v\i)--(v\j);
\draw[add] (v2)--(v3);
\draw[add] (v5)--(v6);
\draw[line] (v3)--(v4);
\draw[line] (v4)--(v5);
\node[above=3pt,ink] at (v0) {$s$};
\node[above=3pt,ink] at (v8) {$t$};
\node[above=4pt,bccTeal,font=\small] at (1.18,0) {prefix};
\node[above=4pt,bccTeal,font=\small] at (6.82,0) {suffix};
\node[above=4pt,accent,font=\small] at (2.68,0) {next};
\node[above=4pt,accent,font=\small] at (5.32,0) {next};
\foreach \i in {0,1,2}\node[below=3pt,ink,font=\small] at (v\i) {$0$};
\foreach \i in {6,7,8}\node[below=3pt,ink,font=\small] at (v\i) {$10$};
\end{tikzpicture}
\caption{The labels below the path show $y$. Each blue arc has tail value zero when read from its nearer end, using $y$ from $s$ and $10-y$ from $t$.}
\label{fig:ends}
\end{figure}

Fix portions with $A\ne H$ and take $P,y$ from Lemma~\ref{lem:gap}. The prefix vertices of $P$ have $y=0$ and the suffix vertices have $y=10$. The two portions are therefore vertex-disjoint, so either can grow by one arc. To extend the suffix, reverse all arcs, keep their names and lengths, and replace $y$ by $10-y$. This preserves every rise since $(10-y(u))-(10-y(v))=\Delta_{uv}y$. In either direction the portion and its next arc have tail value zero (Figure~\ref{fig:ends}).

For a potential $z$ from \eqref{eq:distance} and $0\le\theta<1$, let
\begin{equation}\label{eq:cut}
 Q(z,\theta)=\{e\in E:z(\operatorname{tail}(e))\le\theta\},
\end{equation}
where the tail is taken in the chosen direction. We choose starts and targets so that every $Q(z,\theta)$ covers one more arc at one end and misses at least $b/4$ sampled positions.

\subhead{Choosing a direction}
For a sampled arc $uv$ the two possible tail values are $y(u)$ and $10-y(v)$. If both are below four, then $\Delta_{uv}y>2$. By \eqref{eq:rise}, at most $U/2$ positions fail both tests. In one direction at least $(b-U/2)/2\ge b/4$ sampled tails therefore have value at least four. Read all paths in that direction, replacing $y$ by $10-y$ if needed.

\subhead{Choosing targets by intervals}
List the sampled arcs in path order, first along $P_1$, then along $P_2$, and so on. The same arc may occur several times. On each path, form maximal blocks of sampled tail values at least three. Keep a block if some value in it is at least four. For example, in $0,(3,5,3),2,3,2,(4,5)$ we keep the two blocks in parentheses. Let $R$ consist of the tails in the kept blocks.

Unless it starts at the first sample on its path, a kept block requires a rise from below three to at least four. Skipping vertices cannot increase the total positive rise. By \eqref{eq:rise} there are at most $\kappa+U$ kept blocks. Each is an interval in the original list even when read backward.

\subhead{Choosing starts}
Put $L=\{v:y(v)<1\}$. Since $F_\ell(y)\le F_w(y)\le10J$, Lemma~\ref{lem:starts} allows us to use at most $10J$ starts. For the resulting $z$, every $Q(z,\theta)$ contains the chosen portion of $P$ and its next arc, as their tails have $y=0$ and hence $z=0$. It misses at least $b/4$ sampled positions, since their tails lie in $R$ and have $z=1$.

The sample has the same path order for every choice of portions. We can therefore guess the list once for all $2\kappa$ ends. Each end needs only the endpoints of at most $\kappa+U$ intervals to specify its targets, even if the target set is large.

\begin{algorithm}[!t]
\caption{Constructing the separator family $\F$}\label{alg:fast}
\small
\begin{steps}
\item Include all singletons and their complements. If $\kappa m<b$, return this family. Otherwise try every ordered list of $b$ arcs, allowing repetitions. For each list start a collection with the empty set.
\item Try both directions, all scales in \eqref{eq:scale}, and all choices of at most $\kappa+U$ intervals of the list. Let $R$ be the set of tails of their entries in the chosen direction. Skip $R=\varnothing$.
\item For each $L'\subseteq V\setminus R$ with $|L'|\le10J$, including the empty set, solve \eqref{eq:profit} from $L'$ to $R$ with lengths $\ell$ from \eqref{eq:length}. Compute $z$ by \eqref{eq:distance}. For every $x\in V$ with $z(x)<1$, add $Q(z,z(x))$ to the collection.
\item For each list, form all unions of at most $2\kappa$ sets from its collection. Include each union and its complement in $\F$. Return $\F$.
\end{steps}
\end{algorithm}

There are at most $\kappa m$ positions. If a list is needed, $\kappa^2\le W<b\le\kappa m$, so $\kappa\le m$ and $b\le\kappa m\le m^2$. There are $m^b=N^{O(W)}$ lists. For each list, the interval endpoints, scales, starts and threshold have $N^{O(\kappa+U+d+J)}=N^{O(U)}$ choices. Each search uses a minimum-cost flow algorithm and one shortest path computation from $R$ in the reversed residual graph, both in polynomial time. Since all sets in a union use the same list, Step~4 takes $N^{O(\kappa U)}=N^{O(W)}$ choices per list. Thus $|\F|=N^{O(W)}$ and the total construction time is $N^{O(W)}\poly(\enc)$.

\subsection{Balancing the sample}\label{sec:extension}
We control $\ell$ on $H\setminus A$ but have no bound on $\ell(A)$. If a run meets a portion at another end, we can count it at that end instead.

\begin{lemma}\label{lem:separator}
For every sample of $b$ positions on the optimal paths, Algorithm~\ref{alg:fast} includes a balanced separator.
\end{lemma}
\begin{proof}
Fix a sample $T$ and its list in path order. Number the $2\kappa$ ends by $i$. At each end choose a portion $A_i$, a prefix from $s$ or a suffix from $t$, with arc-disjoint portions on each path. Choose a set $S_i$ from the collection for this list with $A_i\subseteq S_i$ and $T(S_i)\le3b/4$. Put $A=\bigcup_i A_i$ and $S=\bigcup_i S_i$.

\subhead{Counting runs}
Call a run of $S_i$ \emph{active} if it meets $A_i$ or avoids $A$. A run \emph{meets} a portion if they share an arc, even on different paths. Require
\begin{equation}\label{eq:runs}
 \#\{\text{active runs of }S_i\text{ on all paths}\}\le3U\qquad\text{for every }i .
\end{equation}
Every run of $S$ contains an active run. If it meets $A$, choose a position whose arc belongs to some $A_i$. Otherwise choose any position in the run and an $S_i$ containing its arc. In either case the run of $S_i$ through that position is active and lies entirely in the chosen run of $S$, since $S_i\subseteq S$. Distinct runs of $S$ thus contain distinct active runs, so
\begin{equation}\label{eq:runbound}
 \partial(S)\le 2\#\{\text{runs of }S\}\le 2(2\kappa)(3U)=W .
\end{equation}
When $A_i$ grows, no run of an unchanged $S_j$ with $j\ne i$ becomes active. Its portion $A_j$ stays fixed, and any run avoiding the larger union already avoided $A$.

\subhead{Extending one end}
Among all such choices with $T(S)<b/8$, maximize $\sum_i|A_i|$. Empty portions and sets are allowed. Since $A\subseteq S$ and every sampled arc belongs to $H$, we have $A\ne H$. Use the direction, targets and starts from Section~\ref{sec:family}. At some end $i$ we can extend $A_i$ by one arc to $A'_i$ and take $S'_i=Q(z,\theta)$ for any $0\le\theta<1$. We have $A'_i\subseteq S'_i$ and $T(S'_i)\le3b/4$. Put $A'=A\cup A'_i$.

\subhead{Choosing the threshold}
Read all paths in the chosen direction. Consider active runs of $S'_i$ that have a following arc. A run meeting $A'_i$ contains a tail with $y=0$. The following arc has tail value $z>\theta\ge0$, so its tail lies outside $L$ and has $y\ge1$. These rises use disjoint positions. By \eqref{eq:rise} there are at most $U$ such runs.

A run avoiding $A'$ ends on an arc $uv$ outside $A$ with $z(u)\le\theta<z(v)$, since $v$ is the next tail. Let $c(\theta)$ count all positions outside $A$ with this inequality. Each contributes on an interval of length $[\Delta_e z]_+$, so
\[
 \int_0^1 c(\theta)\,d\theta
 =\sum_{j=1}^{\kappa}\sum_{e\in P_j\setminus A}[\Delta_e z]_+
 \le\bar u\left(\sum_{e\in H\setminus A}\ell_e+F_\ell(z)\right)
 \le\bar u(20\kappa(d+1)+10J)\le U .
\]
Choose $0\le\theta<1$ with $c(\theta)\le U$. Since $z=0$ on the nonempty set $L$, the largest vertex value at most $\theta$ exists and defines the same set in \eqref{eq:cut}. Thus Step~3 includes $S'_i$. At most $\kappa$ runs of $S_i^\prime$ have no following arc. In total $S'_i$ has at most $2U+\kappa\le3U$ active runs.

Replace $S_i$ by $S'_i$ and call the new union $S'$. All conditions except possibly $T(S')<b/8$ still hold. The total length has increased by one, so maximality implies
\[
 4W=b/8\le T(S')\le T(S)+T(S'_i)<b/8+3b/4=b-4W .
\]
Together with \eqref{eq:runbound}, this proves \eqref{eq:split}. Step~4 includes $S'$ since all its sets use the same list.
\end{proof}

\subsection{The running time}\label{sec:main}

\begin{theorem}\label{thm:main}
The BC-$(p,q)$-FstCP admits an exact algorithm with running time \eqref{eq:time} for $K\ge2$ and, for $q=0$, running time
\begin{equation}\label{eq:time-flow}
 N^{O(p^4\bar u^2(d+1)^2)}\poly(\enc)\prod_{j=1}^d(B_j+1)^2 .
\end{equation}
\end{theorem}
\begin{proof}
Form the lists of capacity vectors and perturb the costs. Run Algorithm~\ref{alg:fast} to construct $\F$, then Algorithm~\ref{alg:exact} with this family. Lemma~\ref{lem:separator} supplies the separators required by Theorem~\ref{thm:table}. By \eqref{eq:width}, $bW=32W^2=O(\kappa^4\bar u^2(d+1)^2)$. For $q=0$, substituting $\kappa=p$ into \eqref{eq:table} gives \eqref{eq:time-flow}. Otherwise, $\bar u\le\kappa\le K^{1+\min\{p,q+1\}}$ by \eqref{eq:units}, giving \eqref{eq:time}.
\end{proof}

\section{Approximation and Complexity}\label{sec:approximation}
\subsection{One unrestricted budget}\label{sec:one}
\begin{theorem}\label{thm:fptas}
For fixed $p,q,d$, the BC-$(p,q)$-FstCP admits an FPTAS respecting all budgets if at most one budget is unrestricted and the rest are polynomially bounded.
\end{theorem}
\begin{proof}
For $d=0$ the exact algorithm suffices. For $d\ge1$ and $m>0$, let $B_1$ be the possibly unrestricted budget. To remove its value from the running time we minimize $G_1$ and put a small budget on a rounded cost. For functions $\widetilde f_e$ and an integer $H\in\mathbb{Z}_{\ge0}$, we use Theorem~\ref{thm:main} to solve
\[
 \min G_1(x)\qquad
 \text{subject to }\quad \sum_e\widetilde f_e(x_e)\le H,\quad
 G_j(x)\le B_j\ (j\ge2)
\]
with the original capacity and flow requirements (see Algorithm~\ref{alg:scale}). 
The test succeeds if the problem has a solution and the minimum is at most $B_1$.

\begin{algorithm}[!t]
\caption{Approximation with all budgets respected, $0<\varepsilon\le1$}\label{alg:scale}
\small
\begin{steps}
\item Test $\widetilde f_e(a)=\ind{f_e(a)>0}$ and $H=0$. On success return this solution.
\item For every distinct positive cost $C$ in the input tables, put $\Delta=\varepsilon C/m$ and $\widetilde f_e(a)=\floor{f_e(a)/\Delta}$. Search for the least integer $H$ between zero and $\floor{m^2/\varepsilon}$ that passes the test. If one exists, retain the solution.
\item Return a retained solution of least original cost or report infeasibility if none exists.
\end{steps}
\end{algorithm}

Each successful test respects all budgets. Step 1 detects exactly the zero-cost solutions. Suppose an optimum $x^*$ has positive cost and consider the guess $C=\max_e f_e(x^*_e)$.

The rounded cost of $x^*$ is at most $mC/\Delta=m^2/\varepsilon$. Thus Step 2 retains a solution $x$ with
\[
 F(x)\le \Delta\sum_e\widetilde f_e(x_e)+m\Delta
 \le F(x^*)+\varepsilon C\le(1+\varepsilon)F(x^*).
\]
Thus a feasible instance always produces a solution. The test stays successful as $H$ increases, so each guess takes $O(\log(m/\varepsilon))$ tests by binary search. All rounded functions are nondecreasing. Since $H\le m^2/\varepsilon$ and the other budgets are polynomially bounded, the total time is polynomial in $\enc$ and $1/\varepsilon$.
\end{proof}

\subsection{Hardness with unrestricted budgets}\label{sec:hardbudgets}
\begin{theorem}\label{thm:budgets-hard}
For fixed $p\ge1$, $q\ge0$, and $d\ge1$, exact optimization of \eqref{eq:model} is NP-hard if one budget is unrestricted. If $d\ge2$ and two budgets are unrestricted, no polynomial-time constant-factor approximation respecting every budget exists unless $\mathrm{P}=\mathrm{NP}$. Both claims hold on feasible instances in simple DAGs with safe arcs of unit capacity.
\end{theorem}
\begin{proof}
Take a Partition instance with positive integers $a_1,\ldots,a_h$ of sum $2A$. For $p=1$, use a chain of $h$ diamonds, each with two internally disjoint two-arc branches. Place all branch charges on the first arc.

For one budget let the cost and resource-use pairs in diamond $i$ be $(0,a_i)$ and $(a_i,0)$. Set $B_1=A$. A path using zero resource always exists. Identifying each $s$--$t$ path $P$ with its unit-capacity incidence vector, we have $F(P)+G_1(P)=2A$, so a feasible path of cost at most $A$ exists exactly when a partition does.

For two budgets set both bounds to $A$ and use the same pairs as resource uses. Charge one on a common entrance to the chain and zero elsewhere. Add a private path of cost $H\in\mathbb{Z}_{>1}$ using neither resource. Since $G_1(P)+G_2(P)=2A$ on the chain, the optimum is one if a partition exists and $H$ otherwise. Taking $H$ larger than any proposed constant factor proves the claim.

For $p>1$ place the construction behind one unit-capacity arc and add $p-1$ private two-arc $s$--$t$ paths. Exactly one unit must traverse the construction. All new arcs are free. Make all arcs safe and set additional resource charges to zero.
\end{proof}

\subsection{Hardness without budgets}\label{sec:hardparam}
For $p=1$, \citet{journal:bentert:TCS:26} proved that the $q$-FTPP is $\wh$-hard in $q$. Their reduction from a biclique of side size $h$ uses $q=h^2-1$ and unit costs. It works on simple DAGs by orienting the middle edges from left to right and the remaining paths toward $t$. The biclique paths follow these directions, and forgetting directions preserves feasibility. The flow characterization in Section~\ref{sec:fault} assigns capacity $q+1$ to safe arcs and one to vulnerable arcs. Thus the $k$-FCFP is $\wh$-hard in the demand $k=q+1$ even with capacities in $\{1,k\}$ and unit fixed charges.

We now fix the number of failures and vary the required flow. The construction forces the purchase of exactly $p$ middle chains. Each endpoint of these chains then needs $q$ additional paths to withstand failures.

\begin{theorem}\label{thm:w1}
For every fixed $q\ge1$, the $(p,q)$-FstCP is $\wh$-hard in $p$, even on simple layered DAGs with unit capacities and unit costs.
\end{theorem}
\begin{proof}
Reduce from Balanced Biclique, which is $\wh$-hard in the required side size $h$ \citep{journal:lin:JACM:18}. Let $(A\cup B,F)$ be the simple input bipartite graph. Set $p=h^2$ and $L=4h(h+q)+1$. Replace each edge $ab\in F$ by a safe directed chain of $L$ arcs from $a\in A$ to $b\in B$. For each $a\in A$, add $h+q$ two-arc paths from $s$ to $a$. For each $b\in B$, add $h+q$ two-arc paths from $b$ to $t$. All arcs on these outer paths are vulnerable. All chains and outer paths have private internal vertices. They form a layered graph, with each chain and each outer path advancing one layer per arc.

A copy of $K_{h,h}$ supplies $p$ chains. Buy them and all outer paths at their endpoints. The total cost is
\[
 C=pL+4h(h+q)=(p+1)L-1 .
\]
After at most $q$ failures, each endpoint still has at least $h$ outer paths. Assign a distinct surviving path to each incident chain at both ends. This yields $p$ arc-disjoint $s$--$t$ paths.

Conversely, suppose a feasible purchase costs at most $C$. Discard incomplete chains and outer paths, since no $s$--$t$ path can use them. We need at least $p$ chains even without failures. Since $C<(p+1)L$, we can afford exactly $p$. Each must carry one unit after every allowed failure.

Let $A',B'$ be their endpoint sets. At each $v\in A'\cup B'$, let $d_v$ count incident selected chains and $m_v$ count purchased outer paths. For each $v$ separately, fail one arc on each of $\min\{q,m_v\}$ such paths at $v$. The remaining paths must carry $d_v$ units, so $[m_v-q]_+\ge d_v>0$. Thus $m_v\ge d_v+q$. Since $\sum_v d_v=2p$, we obtain
\[
 C\ge pL+2\sum_v m_v\ge pL+4p+2q(\size{A'}+\size{B'}).
\]
Since $C=pL+4p+4hq$ and $q>0$, it follows that $\size{A'}+\size{B'}\le2h$. The input graph is simple, so
\[
 h^2=p\le\size{A'}\size{B'}\le\bigl((\size{A'}+\size{B'})/2\bigr)^2\le h^2 .
\]
Equality forces both sides to have size $h$ and every pair to be adjacent. The construction is polynomial for $h\le\min\{\size A,\size B\}$, which we may assume, and $p$ depends only on $h$.
\end{proof}

\section{Applications}\label{sec:applications}

We now apply Theorem~\ref{thm:main} (and Theorem~\ref{thm:fptas} for the $k$-RSPP) to the problems introduced in Section~\ref{sec:related}. 

\subsection{Flexible connectivity}\label{sec:fault}

\begin{corollary}\label{cor:flexst}
For $p+q\ge2$, the $(p,q)$-FstCP admits an exact algorithm in time $N^{(p+q)^{O(\min\{p,q+1\})}}\poly(\enc)$.
\end{corollary}
\begin{proof}
Set $d=0$, $u_e=1$, and $f_e(1)=c_e$ for all $e\in E$, and leave all internal vertices free and uncapacitated in \eqref{eq:mixed}. Theorem~\ref{thm:main} yields the exact algorithm.
\end{proof}

We next examine whether the $q$-FTPP and $p$-FTFP reduce to the $k$-FCFP (i.e., \eqref{eq:model} with no failures, flow demand $k$, and fixed arc costs $f_e(x_e)=c_e\ind{x_e\ge1}$). A cut with $a$ safe and $b$ vulnerable selected arcs loses exactly $\min\{b,q\}$ arcs in the worst case. By the max-flow min-cut theorem, feasibility requires every $s$--$t$ cut to satisfy
\begin{equation}\label{eq:flexcut}
 a+[b-q]_+\ge p\quad\Longleftrightarrow\quad a\ge p\ \text{or}\ a+b\ge p+q .
\end{equation}
For $p,q\ge2$, no single capacity per arc type and single threshold $k>0$ describe \eqref{eq:flexcut}: the feasible types $(p,0)$ and $(0,p+q)$ would require capacities at least $k/p$ and $k/(p+q)$, respectively, so the infeasible type $(p-1,q)$ would receive capacity at least $k\bigl((p-1)/p+q/(p+q)\bigr)\ge k$ since $pq\ge p+q$.

By contrast, when $p=1$ or $q=1$, the capacity assignments of \citet{conference:adjiashvili:SWAT:22} capture \eqref{eq:flexcut} exactly: a selected arc set $H\subseteq E$ is feasible if and only if it supports an integral $s$--$t$ flow of value $k$ under the arc capacities $u_e$ below:
\[
\begin{array}{c|ccc}
 &\text{Safe}&\text{Vulnerable}& k\\\hline
 \text{$q$-FTPP} & q+1&1&q+1\\
 \text{$p$-FTFP} & p+1&p&p(p+1)
\end{array}
\]
Indeed, for the $q$-FTPP ($p=1$), $a(q+1)+b\ge q+1$ holds exactly when $a\ge1$ or $a+b\ge q+1$. For the $p$-FTFP ($q=1$), $a(p+1)+bp=p(a+b)+a\ge p(p+1)$ holds whenever $a\ge p$ or $a+b\ge p+1$, whereas if $a\le p-1$ and $a+b\le p$ then $p(a+b)+a\le p^2+p-1<p(p+1)$. In either problem, imposing no failures or budgets, flow demand $k$, upper bounds $u_e$, and charges $f_e(x_e)=c_e\ind{x_e\ge1}$ in \eqref{eq:model} yields an equivalent $k$-FCFP instance: the support $H=\{e\in E:x_e\ge1\}$ of any feasible purchase $x$ supports the same flow of value $k$ under capacities $u_e$ at the same cost, and conversely any feasible $H$ yields the feasible purchase $x_e=u_e\ind{e\in H}$.

\begin{corollary}\label{cor:ftp}
For $q\ge1$, the $q$-FTPP admits an exact algorithm in time $N^{O((q+1)^6)}\poly(\enc)$.
\end{corollary}
\begin{proof}
In the equivalent $k$-FCFP instance above, we have $k=q+1$ and $\bar u\le\max_{e\in E}u_e\le q+1$, so $k^4\bar u^2\le(q+1)^6$. Applying Theorem~\ref{thm:main} (with no failures and flow demand $k$, i.e., \eqref{eq:time-flow}) gives the bound for $d=0$.
\end{proof}

\begin{corollary}\label{cor:ftf}
For $p\ge1$, the $p$-FTFP admits an exact algorithm in time $N^{O(p^{10})}\poly(\enc)$.
\end{corollary}
\begin{proof}
In the equivalent $k$-FCFP instance above, we have $k=p(p+1)$ and $\bar u\le\max_{e\in E}u_e\le p+1$, so $k^4\bar u^2\le p^4(p+1)^6=O(p^{10})$. Applying Theorem~\ref{thm:main} (with no failures and flow demand $k$, i.e., \eqref{eq:time-flow}) gives the bound for $d=0$.
\end{proof}

\subsection{Nonlinear integer flows}\label{sec:nonlinear}
For $q=0$ and $p=k$, let $x_z$ count how many of $k$ simple $s$--$t$ paths (repeated paths allowed) use arc or internal vertex $z$. All charges and upper bounds apply to $x_z$.

\begin{corollary}\label{cor:flow}
Nonlinear integer $k$-flow admits an exact algorithm in time $N^{O(k^4\bar u^2(d+1)^2)}\poly(\enc)\allowbreak\prod_{j=1}^d(B_j+1)^2$, where $\bar u$ is the largest capacity bound after vertex splitting and preprocessing (Section~\ref{sec:preliminaries}).
\end{corollary}
\begin{proof}
Split each internal vertex that carries charges or capacity restrictions. Purchasing exactly the path usages is feasible. Conversely, any feasible purchase supports an integral $s$--$t$ flow of value $k$; removing cycles and decomposing the flow yields $k$ simple paths whose usages are at most the purchases, so monotonicity ensures that no charge increases. Apply Theorem~\ref{thm:main}.
\end{proof}

\paragraph{Fixed-charge flows.}
\begin{corollary}\label{cor:fcfp}
For $k\ge1$, the $k$-FCFP admits an exact algorithm in time $N^{O(k^6)}\poly(\enc)$.
\end{corollary}
\begin{proof}
Truncate every capacity bound $u_e$ at $k$, set $d=0$ and $f_e(x_e)=c_e\ind{x_e\ge1}$ for all $e\in E$, and leave all internal vertices free and uncapacitated. Then $\bar u\le k$, so Corollary~\ref{cor:flow} yields time $N^{O(k^6)}\poly(\enc)$. (For $k=1$ the problem is a shortest $s$--$t$ path, and for $k=2$ the cut condition coincides with that of the $1$-FTPP after viewing capacity-$2$ arcs as safe and capacity-$1$ arcs as vulnerable \citep{conference:adjiashvili:SWAT:22}.)
\end{proof}

\paragraph{Paths using shared arcs.}
\begin{corollary}\label{cor:mse}
For $k\ge2$, the $k$-MSEP admits an exact algorithm in time $N^{O(k^6)}\poly(\enc)$.
\end{corollary}
\begin{proof}
Removing cycles from paths cannot increase arc usage, so we may restrict to simple paths. Set $d=0$, $u_e=k$, and $f_e(x_e)=\ind{x_e\ge2}$ for all $e\in E$, and leave all internal vertices free and uncapacitated. Then $\bar u\le k$, and Corollary~\ref{cor:flow} applies.
\end{proof}

\begin{corollary}\label{cor:msepr}
For $1\le r\le k$, the $k$-MSEP-$r$ admits an exact algorithm in time $N^{O(k^6)}\poly(\enc)$.
\end{corollary}
\begin{proof}
Again removing cycles cannot increase arc usage. Set $d=0$, keep the capacity bounds $u_e\le k$, set $f_e(x_e)=w_e\ind{x_e\ge r}$ for all $e\in E$, and leave all internal vertices free and uncapacitated. Since the weights $w_e$ occur only in the objective, their magnitudes enter only via $\poly(\enc)$. As $\bar u\le k$, Corollary~\ref{cor:flow} yields time $N^{O(k^6)}\poly(\enc)$.
\end{proof}

For the $k$-MSEP-$r$ with $r\ge2$, \citet{journal:assadi:ALG:14} obtained the stronger bound $m^{O(k)}$.

\paragraph{Paths using shared vertices.}
\begin{corollary}\label{cor:ldp}
For $k\ge2$ and $\delta\in\mathbb{Z}_{\ge0}$, the $(k,\delta)$-LDP admits an exact algorithm in time $N^{O(k^6)}\poly(\enc)$.
\end{corollary}
\begin{proof}
Reject if $k>m$. Set $u_e=1$ and $f_e(x_e)=c_ex_e$ for all $e\in E$, set $u_v=k$ and $f_v=0$ for all $v\in V\setminus\{s,t\}$, and impose one budget ($d=1$) with $B_1=\min\{\delta,n-2\}$, $g_{1,e}=0$ for all $e\in E$, and $g_{1,v}(x_v)=\ind{x_v\ge2}$ for all $v\in V\setminus\{s,t\}$. Since $u_e=1$ and costs and resource charges are nonnegative, cycle removal and decomposition yield $k$ arc-disjoint simple $s$--$t$ paths at no greater cost or resource use. Here $\bar u\le k$, $(d+1)^2=4$, and $(B_1+1)^2\le(n-1)^2$ is absorbed into $N^{O(k^6)}$. Corollary~\ref{cor:flow} yields the bound.
\end{proof}

\begin{corollary}\label{cor:threshold}
For $2\le r\le k$ and $\delta\in\mathbb{Z}_{\ge0}$, the $(k,\delta,r)$-LDP admits an exact algorithm in time $N^{O(k^4(k-r+1)^2)}\poly(\enc)$.
\end{corollary}
\begin{proof}
Reject immediately if $k>m$, as $k$ arc-disjoint paths cannot exist. Keep unit capacities and linear costs $f_e(x_e)=c_ex_e$ on all original arcs, with zero resource charge. Split each internal vertex $v\in V\setminus\{s,t\}$ into $v^-,v^+$ and add $r-1$ parallel unit arcs from $v^-$ to $v^+$ with zero cost and zero resource charge, together with one arc of capacity $k-r+1$, zero cost, and resource charge $\ind{y>0}$ at flow $y$. Impose a single budget ($d=1$) with $B_1=\min\{\delta,n-2\}$. For $x\in\{0,\ldots,k\}$ units of flow through $v$, the minimum resource use is
\[
 \min\{\ind{y>0}:0\le x-y\le r-1,\ 0\le y\le k-r+1,\ y\in\mathbb{Z}\}
 =\ind{x\ge r},
\]
attained by $y=[x-r+1]_+$ without altering any original arc flow; conversely, $x\ge r$ forces $y>0$, and total capacity restricts $x\le k$. In this arc-only formulation, every arc has capacity at most $k-r+1$ (so $\bar u\le k-r+1$), the graph has size $O(m+nr)=O(N^2)$ since $r\le k\le m$, and $(B_1+1)^2\le(n-1)^2$. Applying Theorem~\ref{thm:main} (with no failures and flow demand $k$, i.e., \eqref{eq:time-flow}) yields time $N^{O(k^4(k-r+1)^2)}\poly(\enc)$.
\end{proof}

\paragraph{Restricted shortest paths.}
\begin{corollary}\label{cor:krsp}
For $k\ge1$, the $k$-RSPP with nonnegative integer delays $d_e$ and delay bound $D\in\mathbb{Z}_{\ge0}$ admits an exact algorithm in time $N^{O(k^4)}(D+1)^2\poly(\enc)$. Moreover, for every fixed $k\ge1$ and arbitrary nonnegative rational delays, the $k$-RSPP admits an FPTAS respecting the delay bound $D$.
\end{corollary}
\begin{proof}
Set $u_e=1$ and $f_e(x_e)=c_ex_e$ for all $e\in E$, impose a single budget ($d=1$) with $B_1=D$ and $g_{1,e}(x_e)=d_ex_e$ for all $e\in E$, and leave all internal vertices free and uncapacitated. As $u_e=1$ and costs and delays are nonnegative, cycle removal and decomposition yield $k$ arc-disjoint simple $s$--$t$ paths at no greater cost or delay. Here $\bar u\le1$ and $(d+1)^2=4$. When $d_e,D\in\mathbb{Z}_{\ge0}$, Corollary~\ref{cor:flow} yields time $N^{O(k^4)}(D+1)^2\poly(\enc)$. For nonnegative rational delays and $D$, multiplying all $d_e$ and $D$ by a common denominator produces an equivalent instance with nonnegative integer delays and encoding length polynomial in $\enc$ (without altering the costs $c_e$ or the feasible set). For fixed $k$, Theorem~\ref{thm:fptas} then yields an FPTAS respecting the original delay bound $D$.
\end{proof}

By Corollaries~\ref{cor:ftp}--\ref{cor:krsp}, we obtain all running-time bounds summarized in Table~\ref{tab:paths}.

\begin{remark}[Undirected links]
The algorithms above extend to undirected graphs with the same asymptotic running times. Replace each undirected link $uv$ by a private directed arc $ab$ inheriting its capacity bound $u_{uv}$, charges, and failure type, and add four free safe arcs $ua,va,bu,bv$ of capacity $u_{uv}$. The new vertices $a$ and $b$ are free and uncapacitated and are excluded from all resource counts on original vertices. Flow in either direction traverses $ab$ (via $uabv$ or $vabu$) and fails simultaneously when $ab$ fails, while projecting paths back to the undirected graph and removing closed subwalks cannot increase usage. The graph size increases only by a constant factor.
\end{remark}

\section*{Acknowledgement}
OpenAI's ChatGPT was used for research exploration, proof checking, and manuscript preparation. The authors independently verified the results, reorganized the paper's structure, rewrote the manuscript, and take full responsibility for its content.

\begingroup
\small
\setlength{\bibsep}{3pt plus .4pt minus .4pt}

\endgroup
\end{document}